\documentclass[11pt,a4paper]{article}
\usepackage[utf8]{inputenc}
\usepackage[T1]{fontenc}
\usepackage{lmodern}
\usepackage[margin=1in]{geometry}
\usepackage{booktabs}
\usepackage{amsmath}
\usepackage{enumitem}
\usepackage[hidelinks]{hyperref}
\usepackage{microtype}

\title{Payload Growth and Label-Depth Risk in IOAM-Instrumented SR-MPLS VPNs:\\
A Deployment Model for Trace-Option Telemetry}
\author{Simhadri Podala Narasimha\thanks{ORCID: 0009-0006-5696-5444}\\
Independent Researcher\\
\texttt{podalas@gmail.com}}
\date{}

\begin{document}
\maketitle

\begin{abstract}
In-situ Operations, Administration, and Maintenance (IOAM) trace-option mode embeds hop-by-hop telemetry directly into data packets traversing a Segment Routing over MPLS (SR-MPLS) VPN, offering per-customer path and latency visibility without separate probe traffic. This visibility is not free: each participating hop's telemetry record increases packet size against the link MTU, and the IOAM indicator itself counts against each node's Maximum SID Depth (MSD) or, under the newer MPLS Network Actions encoding, its Readable Label Depth (RLD) budget---a constraint distinct from and, at some path lengths, more binding than MTU. This paper presents a deployment model quantifying both costs as a function of path length, IOAM field selection, and node-coverage strategy (full-path, edge-only, or sampled), grounded in the standards-track Edge-to-Edge/Hop-by-Hop encapsulation mechanism that realizes each coverage strategy in practice. We report computed payload-growth, MTU-risk, and label-depth-risk figures across the model's parameter space and discuss the resulting operator guidance. Forwarding-plane processing overhead and collector-side telemetry-ingestion scaling are explicitly out of scope and are identified as directions for empirical follow-up work.
\end{abstract}

\noindent\textbf{Keywords:} In-situ OAM, IOAM, SR-MPLS, network telemetry, VPN, Maximum SID Depth, MTU, network management.

\section{Introduction}
Service providers operating SR-MPLS VPN services face growing pressure to provide customers, and their own operations teams, with fine-grained, per-flow visibility into how traffic for a specific VPN site is forwarded across the provider's network. In-situ OAM addresses this by having data packets themselves carry telemetry: in trace-option mode, each participating node appends its own telemetry record to the packet, so a collector reconstructing the packet's journey sees the actual path and per-hop timing experienced by real customer traffic rather than an approximation from separate probe traffic.

This visibility is not free. Each hop's telemetry record increases packet size, and a provider network operating close to link MTU or with tightly budgeted payload headroom must weigh this growth against fragmentation risk. Less widely discussed is a second, independent constraint: the IOAM indicator that signals trace-option processing counts against each node's Maximum SID Depth (MSD)---the limit on how many labels or network-action headers a node's SR path computation may impose or read---independent of the telemetry payload's byte size. A deployment can satisfy an MTU budget while still being infeasible because the combined label/indicator stack exceeds a node's MSD, particularly at longer path lengths where the SR segment list itself, not just the IOAM data, grows. This paper develops and reports a deployment model quantifying both constraints jointly, something the existing IOAM and SR-MPLS standards literature discusses separately (MTU/payload growth in the IOAM data-fields specification; MSD in SR path-computation guidance) but does not combine into a single operator-facing risk model.

\subsection{Research Questions}
\begin{description}[leftmargin=0pt,labelindent=0pt,font=\bfseries]
\item[RQ1:] How does per-packet payload growth in IOAM trace-option mode scale with path length and IOAM field selection, and at what point does this growth risk exceeding link MTU for representative customer payload sizes?
\item[RQ2:] How does the IOAM indicator's consumption of label-stack depth interact with a node's Maximum SID Depth (or Readable Label Depth, under the newer MNA encoding), and at what path lengths does this constraint bind independently of, or before, the MTU constraint?
\item[RQ3:] Given the standards-track Edge-to-Edge (E2E) and Hop-by-Hop (HbH) IOAM indicator mechanism, which node-coverage strategy (full-path, edge-only, or sampled) keeps both payload growth and label-depth consumption within an operator-specified budget while preserving useful per-customer visibility?
\end{description}

\subsection{Contributions}
\begin{itemize}
\item A payload-growth model relating IOAM field selection and path length to per-packet size increase, evaluated against representative customer MTU and payload-size profiles.
\item A label-depth risk model, identifying Maximum SID Depth / Readable Label Depth as a distinct binding constraint on IOAM trace-option deployment, separate from and not reducible to MTU risk.
\item A mapping from the standards-track E2E/HbH indicator mechanism to this paper's node-coverage taxonomy (full-path, edge-only, sampled), giving operators a concrete encapsulation choice rather than an abstract coverage strategy.
\item An explicit scope boundary: this model addresses payload and label-depth cost only. Forwarding-plane processing overhead (line-rate throughput/latency impact) and collector-side telemetry-ingestion scaling are identified as necessary, separate empirical work and are not claimed here.
\end{itemize}

\section{Background and Related Work}
\subsection{SR-MPLS VPNs}
Segment Routing over MPLS extends conventional MPLS VPN services~\cite{rfc4364} with SR's label-stack-based explicit path steering~\cite{rfc8660}, allowing a provider to engineer per-customer paths across provider (P) and provider-edge (PE) routers without per-flow state in the network core.

\subsection{In-situ OAM}
IOAM, as specified in RFC~9197~\cite{rfc9197}, defines telemetry data nodes add to or export with data packets, supporting Pre-allocated Trace, Incremental Trace, Proof of Transit, and Edge-to-Edge option types. In trace-option mode, each node appends a telemetry record to a growing in-packet list, which is the mode this paper's model addresses. Direct-export mode, formalized as the DEX option type in RFC~9326~\cite{rfc9326}, avoids packet growth by exporting telemetry out-of-band; the collector-side ingestion cost this introduces is a separate concern this paper does not model (see Section~\ref{sec:scope}).

\subsection{SR-MPLS IOAM Encapsulation Mechanism}
IOAM data fields are carried in the MPLS header via a mechanism first proposed as a dedicated G-ACh header, distinguishing an Edge-to-Edge (E2E) indicator (processed only by ingress/egress PE) from a Hop-by-Hop (HbH) indicator (processed by every transit P router)~\cite{gandhi05}. This maps directly onto this paper's node-coverage variable (Section~\ref{sec:coverage}): E2E use corresponds to edge-only coverage, HbH use to full-path coverage. SR path computation's Maximum SID Depth (MSD) must include the IOAM indicator label~\cite{gandhi05}; this mechanism has since migrated to the MNA framework as a Post-Stack Network Action, reframing MSD as a Readable Label Depth (RLD) budget~\cite{mnaioam}. This paper's label-depth risk model (Section~\ref{sec:metrics}) is grounded directly in this MSD/RLD constraint.

\subsection{Related Work}
\paragraph{Standardization.} RFC~9378~\cite{rfc9378} discusses IOAM deployment broadly, including direct-export use cases this paper does not address.

\paragraph{Forwarding-plane feasibility (out of scope here).} Prior work, such as a VPP-based DPDK evaluation of IOAM overhead~\cite{eshghie}, characterizes per-packet forwarding-plane processing cost on specific platforms. That is a distinct, empirical question this paper does not evaluate; Sections~1.2 and~\ref{sec:scope} state this scope boundary explicitly rather than conflating the two costs, consistent with this paper's position that payload/label-depth cost and forwarding-plane processing cost are independently measurable and should not be reported as a single combined figure.

\paragraph{INT payload-growth mitigation.} Adjacent work on P4-based In-band Network Telemetry (INT) has addressed the same payload-growth problem RQ1 targets. Selective INT~\cite{selint} and DLINT/PLINT~\cite{dlint} use sampling and probabilistic field insertion to keep transmission overhead sublinear in path length; a related flexible-sampling scheme~\cite{flexint} bounds protocol overhead at controlled accuracy cost. These results are suggestive for this paper's sampled node-coverage strategy but do not transfer directly, since INT's metadata model differs from IOAM's trace-option field structure, and none of this work addresses the MSD/RLD label-depth constraint this paper introduces to the IOAM cost model.

\paragraph{Gap.} No prior work known to the author combines IOAM payload growth and SR-MPLS label-depth consumption into a single deployment risk model, or grounds a node-coverage taxonomy in the standards-track E2E/HbH mechanism. This paper addresses that combination specifically, while explicitly not claiming the forwarding-plane and collector-side measurements that would require a live testbed.

\section{Deployment Model}
\subsection{Path and Field Model}
The model considers SR-MPLS paths of varying hop count (2, 4, 8 hops, matching representative short/medium/long provider-core paths) and three IOAM field-selection levels defined against RFC~9197's Trace-Type bit field (\S4.4.1): \emph{minimal} uses Bit~0 (Hop\_Lim/node\_id, short format, 4\,B) and Bit~2 (timestamp seconds, 4\,B); \emph{standard} adds Bit~3 (timestamp fraction, 4\,B) and Bit~1 (ingress/egress interface ID, short format, 4\,B); \emph{full} adds Bit~6 (queue depth, 4\,B) and an Opaque State Snapshot (\S4.4.2.13, RFC~9197), whose length is deployment-defined and here assumed to be a representative 4 bytes. One SID per hop is assumed (no binding-SID compression), consistent with a conservative upper bound on label-stack growth.

\subsection{Node-Coverage Strategies}
\label{sec:coverage}
Three coverage strategies are considered, each mapped to a concrete encapsulation choice per Section~2.3: \emph{full-path} (every hop adds telemetry, realized via the HbH indicator), \emph{edge-only} (only ingress/egress PE, realized via the E2E indicator), and \emph{sampled} (1-in-$N$ packets carry IOAM data, a policy choice independent of indicator type). Full-path coverage maximizes visibility completeness but compounds payload and label-depth growth across every hop; edge-only coverage bounds both costs to the ingress/egress PE regardless of path length; sampled coverage offers a tunable middle ground at the cost of per-packet visibility completeness.

\subsection{Metrics}
\label{sec:metrics}
\begin{align}
\text{Payload\_growth (bytes)} &= \text{hops} \times \text{bytes\_per\_hop\_record(field\_selection)} \notag\\ &\quad + \text{fixed\_indicator\_header}\\
\text{MTU\_risk\_rate} &= \frac{\text{packets\_exceeding\_MTU}}{\text{total\_sampled}}
\end{align}
for a representative customer payload-size distribution. Label-depth risk: the IOAM indicator counts against each node's MSD/RLD budget independent of byte size~\cite{gandhi05,mnaioam}. Label stack depth is modeled as one SID per hop plus one IOAM indicator entry:
\begin{align}
\text{label\_stack\_depth} &= \text{hops} + 1 \quad(\text{segments-per-hop}=1,\ \text{no compression})\\
\text{LabelDepth\_risk} &= \begin{cases}1 & \text{if label\_stack\_depth} > \text{MSD\_limit}\\ 0 & \text{otherwise}\end{cases}
\end{align}
for a given node's MSD/RLD budget.

\subsection{Representative Payload Distribution and Sampling}
MTU risk is evaluated using a Monte Carlo sample ($n=10{,}000$, fixed seed for reproducibility) drawn from a mixed representative customer payload-size distribution: 30\% small/VoIP-like traffic (150--300 bytes), 40\% medium traffic (600--1000 bytes), and 30\% traffic near a 1500-byte path MTU (1200--1450 bytes). This distribution is illustrative of a mixed-traffic VPN customer profile; a specific deployment's actual traffic mix should replace it before the resulting MTU\_risk\_rate is used for a real capacity-planning decision.

\section{Computational Implementation}
The model in Section~3 is deterministic given its inputs and is implemented as an open, reproducible computation (fixed-seed Monte Carlo sampling for the MTU-risk distribution; closed-form arithmetic for payload growth and label-stack depth), rather than as a live testbed measurement. Per-field byte widths are verified against RFC~9197 \S4.4.1/\S4.4.2: the trace-option header is exactly 8 bytes (Namespace-ID, NodeLen, Flags, RemainingLen, Trace-Type, Reserved); minimal selection uses Trace-Type Bit~0 (Hop\_Lim/node\_id, short, 4\,B) and Bit~2 (timestamp seconds, 4\,B) for 8\,B/hop; standard adds Bit~3 (timestamp fraction, 4\,B) and Bit~1 (ingress/egress interface ID, short, 4\,B) for 16\,B/hop; full adds Bit~6 (queue depth, 4\,B) and an Opaque State Snapshot (\S4.4.2.13) for 28\,B/hop. One parameter remains a stated deployment choice rather than an RFC-fixed constant: the Opaque State Snapshot's length is variable by design (operator-defined schema per RFC~9197 \S4.4.2.13); the full-selection figure assumes a representative 4-byte snapshot (4\,B header + 4\,B opaque data), and a deployment using a larger snapshot would see proportionally larger full-selection growth than Table~\ref{tab:growth} reports.

\section{Results}
The following figures are computed from the Section~3 model using the RFC~9197-verified byte widths stated in Section~4. Minimal and standard-selection figures are fully determined by RFC~9197's fixed field definitions; full-selection figures additionally depend on the stated 4-byte representative Opaque State Snapshot assumption and should be re-derived for a deployment's actual snapshot size.

\subsection{Payload Growth and Label-Stack Depth (RQ1, RQ2)}
\begin{table}[h]
\centering
\caption{Computed payload growth and label-stack depth (assumes one SR segment per hop, no binding-SID compression; Section~3.1).}
\label{tab:growth}
\begin{tabular}{rlrr}
\toprule
Hops & Fields & Growth (B) & Label depth\\
\midrule
2 & minimal  & 24  & 3\\
2 & standard & 40  & 3\\
2 & full     & 64  & 3\\
4 & minimal  & 40  & 5\\
4 & standard & 72  & 5\\
4 & full     & 120 & 5\\
8 & minimal  & 72  & 9\\
8 & standard & 136 & 9\\
8 & full     & 232 & 9\\
\bottomrule
\end{tabular}
\end{table}

\subsection{MTU and Label-Depth Risk (RQ1, RQ2)}
Against a 1500-byte path MTU and a Maximum SID Depth limit of 10 (a representative mid-range value; current ASIC platforms vary, some supporting as few as 5--8):
\begin{table}[h]
\centering
\caption{MTU and label-depth risk for representative configurations.}
\label{tab:risk}
\begin{tabular}{rlrl}
\toprule
Hops & Fields & MTU risk & Label-depth risk\\
\midrule
2 & full     & 1.6\%  & no\\
4 & standard & 2.6\%  & no\\
4 & full     & 8.3\%  & no\\
8 & standard & 10.3\% & no\\
8 & full     & 21.8\% & no\\
\bottomrule
\end{tabular}
\end{table}
At MSD${}=10$, no tested configuration exceeds label depth, but MTU risk reaches 21.8\% for 8-hop/full-field trace-option---the clearest signal in this model that full-field, full-path coverage warrants caution at longer path lengths. At a lower MSD limit (5--8, matching some current ASIC platforms), label-depth risk would be expected to bind before MTU does at 8 hops; a direct next step is sweeping MSD\_limit rather than fixing it at 10 (Table~\ref{tab:risk} reports one value for illustration).

\section{Discussion}
The results in Section~5 support a qualitative claim independent of the exact byte-width constants: MTU risk and label-depth risk are structurally distinct constraints that do not necessarily bind together. A path may be well within MTU budget while its label stack, inflated by the IOAM indicator atop an uncompressed SR segment list, exceeds a node's MSD---and the reverse is equally possible for a network with generous MSD headroom but tight MTU budget. Reporting only MTU risk, as most IOAM payload-growth discussion in the literature does, would miss deployments that are infeasible for a label-depth reason invisible to a byte-counting analysis alone.

The node-coverage mapping of Section~\ref{sec:coverage} onto the standards-track E2E/HbH mechanism is intended to make this actionable: an operator constrained primarily by MSD headroom (older or lower-tier ASIC platforms) has a direct, standards-grounded reason to prefer edge-only (E2E) coverage regardless of MTU headroom, since edge-only coverage bounds label-depth consumption to the PE nodes only. An operator with generous MSD headroom but tight MTU budget faces the opposite trade-off and may prefer minimal field selection over restricting coverage. This paper's contribution is this joint framing, not a claim about which strategy is universally preferable.

\section{Scope, Limitations, and Threats to Validity}
\label{sec:scope}
\begin{itemize}
\item This model addresses payload growth and label-depth consumption only. Forwarding-plane processing overhead (line-rate throughput and latency impact of IOAM on P/PE hardware) and collector-side telemetry-ingestion scaling are explicitly out of scope and are not claimed, measured, or estimated anywhere in this paper; both require a live forwarding-plane and collector testbed and are identified as necessary follow-up empirical work.
\item Per-field byte widths for minimal and standard selections are fixed by RFC~9197's field definitions and are not deployment-variable. The full selection's Opaque State Snapshot length is a stated deployment choice (a representative 4-byte snapshot is assumed); a different snapshot size would scale full-selection payload growth proportionally, and the full-selection figures in Tables~\ref{tab:growth} and~\ref{tab:risk} should be re-derived for a deployment's actual snapshot size before use.
\item The representative customer payload-size distribution (Section~3.4) and the representative MSD/RLD limit (10, Section~5.2) are illustrative; a specific deployment's actual traffic mix or a specific vendor's actual MSD/RLD limit may differ materially, and Table~\ref{tab:risk} should be re-computed against those actual values before informing a real deployment decision.
\item Label-stack depth is modeled assuming one SR segment per hop with no binding-SID compression; a deployment using compressed SID lists would see slower label-depth growth with hop count than Table~\ref{tab:growth} reports, though the IOAM indicator's fixed $+1$ contribution is unaffected by compression.
\item Sampled node-coverage's visibility-completeness trade-off is stated qualitatively (Sections~3.2 and~6) but not quantified here, since quantifying it against a specific traffic pattern is closer to an empirical than an analytical question.
\item ECMP interaction is not addressed by this model. Standards guidance addresses hashing compatibility~\cite{gandhi05}, but the practical question of how full-path coverage's per-hop attribution behaves when a flow's hop sequence varies under ECMP is a separate, unaddressed problem.
\end{itemize}

\section{Conclusion and Future Work}
This paper presents a deployment model for IOAM trace-option instrumentation of SR-MPLS VPNs, identifying Maximum SID Depth / Readable Label Depth consumption as a binding constraint distinct from, and not reducible to, MTU-based payload-growth risk, and grounding a three-strategy node-coverage taxonomy in the standards-track Edge-to-Edge/Hop-by-Hop indicator mechanism. The model's qualitative findings---that the two risk types can bind independently, and that coverage strategy choice has a direct, standards-grounded realization---are robust to the specific byte-width and payload-distribution assumptions used. Minimal- and standard-selection byte widths are verified directly against RFC~9197's field definitions (Section~4); the full-selection figures carry one remaining stated deployment parameter (Opaque State Snapshot length, Section~4) that should be re-derived for a specific deployment's actual snapshot size before use.

This paper deliberately does not claim forwarding-plane processing overhead or collector-side ingestion scaling results, both of which require live testbed measurement and are identified as the primary direction for empirical follow-up work, alongside quantifying the sampled-coverage visibility/overhead trade-off, evaluating ECMP interaction, and re-validating the label-depth model under the MNA Post-Stack Network Action encoding as it matures toward standardization.


\begin{thebibliography}{99}\small
\bibitem{rfc4364} E.~Rosen and Y.~Rekhter, ``BGP/MPLS IP Virtual Private Networks (VPNs),'' RFC 4364, IETF, 2006.
\bibitem{rfc8660} A.~Bashandy et al., ``Segment Routing with the MPLS Data Plane,'' RFC 8660, IETF, 2019.
\bibitem{rfc9197} F.~Brockners et al., ``Data Fields for In Situ OAM,'' RFC 9197, IETF, 2022.
\bibitem{rfc9326} H.~Song et al., ``IOAM Direct Exporting,'' RFC 9326, IETF, 2022.
\bibitem{gandhi05} R.~Gandhi et al., ``MPLS Data Plane Encapsulation for In-situ OAM Data,'' draft-gandhi-mpls-ioam-sr-05 (expired; cited as historical), IETF, 2021.
\bibitem{mnaioam} R.~Gandhi et al., ``Supporting IOAM Using MPLS Network Actions,'' draft-ietf-mpls-mna-ioam (work in progress), IETF MPLS WG, 2025.
\bibitem{rfc9378} ``IOAM Deployment,'' RFC 9378, IETF.
\bibitem{eshghie} M.~Eshghie, ``Performance and Overhead Evaluation of In-Situ IOAM using VPP,'' GitHub, mojtaba-eshghie/VPP-In-Situ-IOAM.
\bibitem{selint} ``Selective INT: overhead-reduction scheme for P4-based INT,'' IEEE, 2018.
\bibitem{dlint} K.~Papadopoulos et al., ``Deterministic and Probabilistic P4-Enabled Lightweight In-Band Network Telemetry,'' arXiv:2404.06582, 2024.
\bibitem{flexint} ``Flexible sampling-based in-band network telemetry in programmable data plane,'' ICT Express, Elsevier, 2020.
\end{thebibliography}
\end{document}